\documentclass[letter]{aa}     

\usepackage{kotex}
\usepackage{graphicx}

\usepackage{xcolor}

\usepackage{graphicx}
\usepackage{txfonts}
\usepackage{lipsum}
\usepackage{subcaption}         
\usepackage{lscape}             
\usepackage{placeins}           
                                
\begin{document}

   \title{One companion too many?\\ 
   Reassessing Albireo Ad and the radial-velocity-inferred mass of Ac}

\titlerunning{Albireo Ad and the mass of Ac}
\authorrunning{Lee et al.}


%
%
%
\author{
Byeong-Cheol Lee (이병철)\inst{1,2}\corrauth{bclee@kasi.re.kr}        
 \and Myeong-Gu Park (박명구)\inst{3}\email{mgp@knu.ac.kr}
 \and Artie P. Hatzes\inst{4}\email{artie@tls-tautenburg.de}
 \and Huan-Yu Teng\inst{5}\email{hyteng@bao.ac.cn}
 \and Shenghong Gu \inst{6}\email{shenghonggu@ynao.ac.cn}
 \and Yeon-Ho Choi (최연호)\inst{1}\email{yhc@kasi.re.kr}
 \and Beomdu Lim (임범두)\inst{7}\email{bdlim1210@gmail.com}
 \and Gazinur Galazutdinov\inst{8,9}\email{runizag@gmail.com}
 \and Jae-Rim Koo (구재림)\inst{1}\email{kkoojr@gmail.com}
 \and Tae-Yang Bang (방태양)\inst{3}\email{qkdxodid1230@knu.ac.kr}
 \and Hyeong-Ill Oh (오형일)\inst{1,3}\email{ymy501@kasi.re.kr}
 \and Sang-Hee Kim (김상희)\inst{10}\email{kgoonsu@hanmail.net}
 \and David Mkrtichian\inst{11}\email{davidmkrt@gmail.com}
 \and Gennady Valyavin\inst{9}\email{gvalyavin@sao.ru}
}

\institute{
 Korea Astronomy and Space Science Institute, 776, Daedeokdae-Ro, Yuseong-gu, Daejeon 34055, Korea
\and University of Science and Technology (UST), 217 Gajeong-ro, Yuseong-gu, Daejeon 34113, Korea
\and Department of Astronomy and Atmospheric Sciences, Kyungpook National University, Daegu 41566, Korea
\and Th{\"u}ringer Landessternwarte Tautenburg, Sternwarte 5, 07778 Tautenburg, Germany
\and National Astronomical Observatories, Chinese Academy of Sciences, Beijing 100101, China
\and Yunnan Observatories, Chinese Academy of Sciences, Kunming 650216, People’s Republic of China
\and Department of Earth Science Education, Kongju National University, 56 Gongjudaehak-ro, Gongju-si 32588, Korea
\and Federal State Budget Scientific Institution Crimean Astrophysical Observatory of Russian AS, Nauchny 298409, Crimea
\and Special Astrophysical Observatory of the Russian AS, Nizhnij Arkhyz 369167, Russia
\and Pocheon Art Valley Astronomical Science Museum, 234 Artvalley-ro, Sinbuk-myeon, Pocheon City, Gyeonggi-do, Korea
\and National Astronomical Research Institute of Thailand, Chiang Mai 50180, Thailand
}

\date{Received November 5, 2026}

 
  \abstract
{Albireo Ad has been proposed as the origin of a 371-day radial velocity (RV) signal with a semi-amplitude of $341~\mathrm{m\,s^{-1}}$ in Albireo Aa. We reassessed this signal using independent observations from the Bohyunsan Observatory Echelle Spectrograph and the Network of Robotic Echelle Spectrographs spanning 2003--2026. After subtraction of the Aa--Ac orbital contribution, no significant periodicity is recovered near 371~d, and the residual rms is $33.7~\mathrm{m\,s^{-1}}$.
Line-bisector, Na\,I D$_1$, and H$\alpha$ diagnostics show no corresponding periodicity.
These results cast serious doubt on the persistence of the reported Keplerian signal.
Combining our observations with historical RVs spanning 1898--2026 yields $P=121.20^{+3.59}_{-3.44}$~yr,
$K_{\rm Aa}=2.080^{+0.286}_{-0.279}~\mathrm{km\,s^{-1}}$, and $e=0.203^{+0.043}_{-0.042}$.
The semi-amplitude is approximately 29\% smaller than the published joint RV--astrometric value.
For a fixed $M_{\mathrm{Aa}}=5.2\,M_\odot$ and $i=156.15^\circ$, the RV mass function gives a conditional estimate of $M_{\mathrm{Ac}}=3.55^{+0.76}_{-0.67}\,M_\odot$. This value is closer to the evolutionary estimate of $2.7\,M_\odot$ than to the earlier dynamical value of $5.23\,M_\odot$. This conditional estimate reduces the RV-inferred mass excess under the adopted assumptions; however, astrometric evidence of an additional unseen companion to Ac must be reassessed through a new joint RV–astrometric analysis.}


   \maketitle
\nolinenumbers

\section{Introduction}
Albireo ($\beta$~Cygni) is a bright visual double comprising components A and B,
whose gravitational association remains uncertain. The brighter component,
Albireo A, is itself a binary consisting of the K-type bright giant Aa and
the late-B main-sequence companion Ac \citep{2021MNRAS.502..328D}.
The designation Ab refers to a previously reported close component whose
existence remains unconfirmed, whereas Ad denotes the additional companion
proposed from the approximately 371-day radial velocity (RV) signal \citep{2022A&A...661A..49J}.

Historical RV observations of Albireo~A comprise Lick measurements ranging from 1898--1926, LARC and CORAVEL observations, and TIGRE/HEROS spectroscopy \citep{1928PLicO..16....1C,1981PASP...93..323H,2005A&A...430..165F,2021MNRAS.502..328D}. 
\citet{2018A&A...620L...2B} discuss a speculative black-hole companion to Aa under an alternative 69-year orbital solution. Combining historical RVs with speckle interferometry and \textit{Hipparcos}--\textit{Gaia} astrometry, \citet{2021MNRAS.502..328D} derive an Aa--Ac orbital period of $121.65^{+3.34}_{-2.90}$~yr and a mass ratio of $q=M_{\rm Ac}/M_{\rm Aa}=1.25^{+0.19}_{-0.17}$, the latter inconsistent with stellar-property estimates. Their dynamical mass associated with Ac, $5.23^{+3.08}_{-1.69}\,M_\odot$, has a higher central value than the evolutionary estimate of $2.7\pm0.1\,M_\odot$ for its visible component, motivating the hypothesis that Ac might itself be an unresolved binary with a stellar or dark companion.

\citet{2022A&A...661A..49J} report an RV signal in Aa with $P=371.2\pm5.6$~d and $K=0.341\pm0.025~\mathrm{km\,s^{-1}}$ from 44 TIGRE/HEROS measurements obtained from 2018--2022, attributing it to a companion designated Albireo~Ad. Adopting $M_{\rm Aa}=5.2\pm0.1\,M_\odot$, they infer a minimum companion mass of $M_{\rm Ad}\sin i_{\rm Ad}=0.0345\pm0.0026\,M_\odot$. Assuming $i_{\rm Ad}=156.15^\circ$, equal to the Aa--Ac orbital inclination, yields $M_{\rm Ad}=0.085\pm0.007\,M_\odot$. The proposed Ad companion would orbit Aa and cannot account
for the inferred mass excess associated with Ac. The persistence of the 371-day signal and the Ac mass discrepancy
therefore require separate observational tests.

We combined independent RV measurements from the Bohyunsan Observatory Echelle Spectrograph (BOES; \citealt{2007PASP..119.1052K}) and the Network of Robotic Echelle Spectrographs (NRES; \citealt{2018SPIE10702E..6CS}) with historical RVs to reassess the reported 371-day signal and refine the Aa--Ac RV orbit. We used the RV mass function to estimate the mass associated with Ac at a fixed primary mass and orbital inclination.
 After subtracting the long-period component, we tested the signal’s persistence at its reported amplitude and examined line-profile and
50 chromospheric diagnostics for stellar variability.

\section{Observations and data reduction}
Albireo~A has been monitored since 2003 as part of our RV survey of 55 K giants aimed at detecting substellar companions \citep{2011A&A...529A.134L}. Spectra obtained from 2003--2026 with the BOES on the 1.8\,m telescope at the Bohyunsan Optical Astronomy Observatory (BOAO) cover approximately 3500--10\,500~\AA\ at $R \simeq 90\,000$, using an 80~$\mu$m fiber. Exposure times of 120--180~s typically yield signal-to-noise ratios exceeding 200 in the iodine (I$_2$) absorption region.
Precise RVs were extracted from the iodine-cell spectra using RVI2CELL \citep{2007PKAS...22...75H}, which implements iodine forward modeling \citep{1995PASP..107..966V,1996PASP..108..500B,2000A&A...362..585E}. Long-term monitoring of the RV standard $\tau$~Ceti yields a standard deviation of approximately $7-8~\mathrm{m\,s^{-1}}$ from 2003--2021, demonstrating the stability of the BOES RV system \citep{2023A&A...678A.106L}. The BOES RV measurements are listed in Table~\ref{tab1} of Appendix~A.

Additional spectra of Albireo~A were obtained from 2025--2026 with the NRES at the McDonald and Wise sites of Las Cumbres Observatory \citep{2013PASP..125.1031B}. NRES covers approximately 3800--8600~\AA\ at $R \simeq 53\,000$. Exposures of 60--120~s yield typical signal-to-noise ratios of 200--300. These spectra were processed with BANZAI-NRES\footnote{\url{https://banzai-nres.readthedocs.io/}}, built on the BANZAI framework \citep{2018SPIE10707E..0KM}, using \texttt{xwavecal} for wavelength calibration \citep{2020AJ....160...25B}. Radial velocities were measured by order-by-order cross-correlation with the best-matching PHOENIX template \citep{2013A&A...553A...6H} and corrected to the barycentric frame \citep{2014PASP..126..838W}. The measurements, with a mean formal uncertainty of $47.4~\mathrm{m\,s^{-1}}$, are listed in Table~\ref{tab2} of Appendix~A.

\section{Orbital solution}
\subsection{RV variations and period search}
\begin{figure}[!t]
\centering
\includegraphics[width=8.5cm]{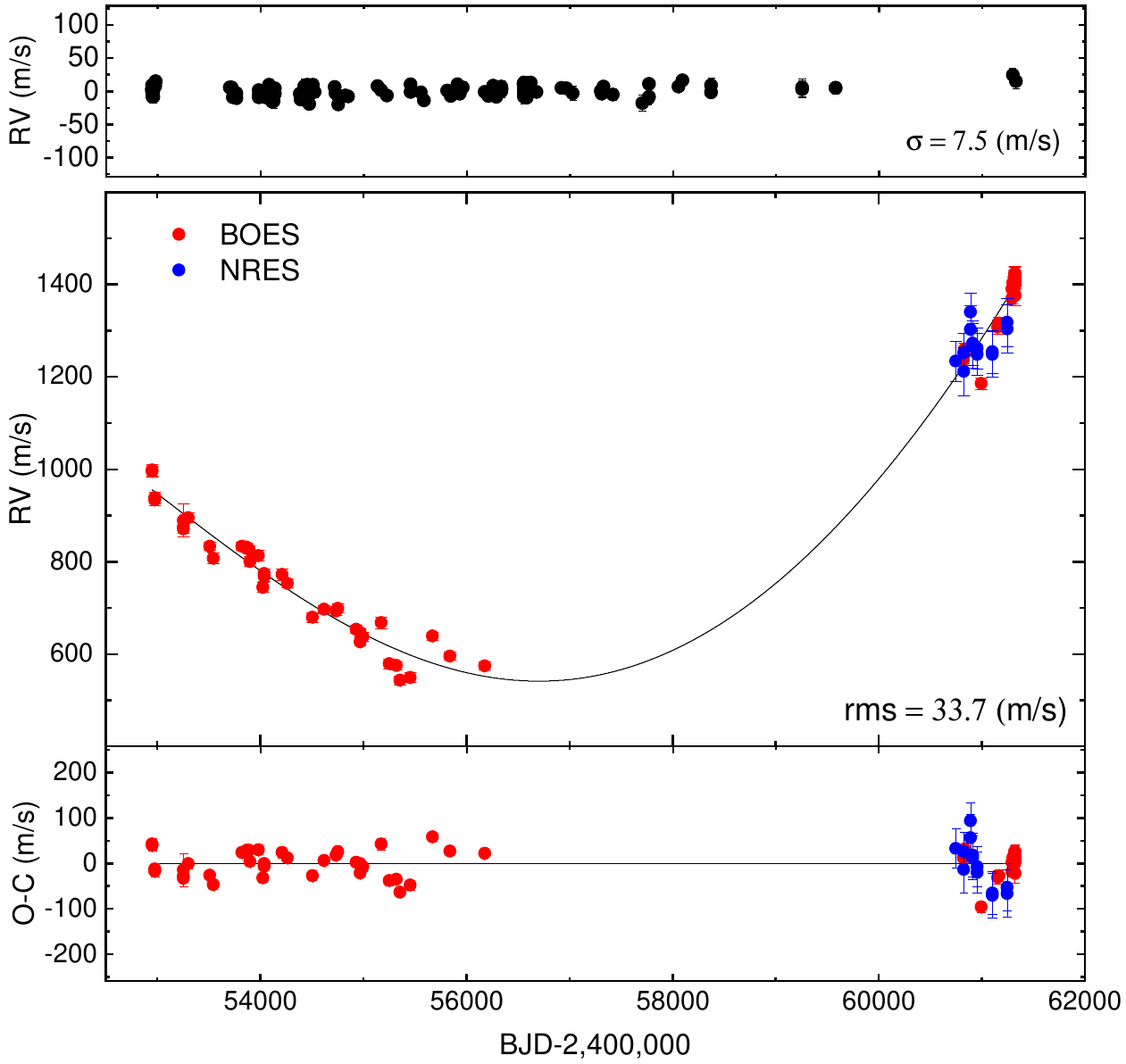}
\caption{Top: RV variations of the standard star $\tau$~Ceti ($\sigma=7.5~\mathrm{m\,s^{-1}}$). Middle: Albireo Aa RVs from BOES (red) and NRES (blue), with the fitted long-period model (solid curve). Bottom: Post-fit residuals ($\mathrm{rms}=33.7~\mathrm{m\,s^{-1}}$).}
\label{f1}
\end{figure}

The BOES and NRES RVs show a pronounced long-term variation consistent with the Aa--Ac orbit (Fig.~\ref{f1}, middle panel). The fitted minimum near BJD~2456700 lies within the observational gap. Since our observations cover only a fraction of the approximately 121-year orbit, historical measurements were required to constrain the orbital parameters. After subtraction of the long-period model, the residuals have a scatter of $33.7~\mathrm{m\,s^{-1}}$ and generally remain within $\pm100~\mathrm{m\,s^{-1}}$ (bottom panel). The $\tau$~Ceti measurements provide a separate check of BOES stability (top panel).

The Generalized Lomb--Scargle (GLS) periodograms \citep{2009A&A...496..577Z} show no peak exceeding the 1\% FAP threshold near 371~days in either the original RVs or the residuals. Together with residual variations substantially that are smaller than the reported semi-amplitude of $341\pm25~\mathrm{m\,s^{-1}}$ \citep{2022A&A...661A..49J}, this non-detection challenges the persistence of the proposed signal. However, the residual scatter alone does not provide an upper limit on its semi-amplitude, because detectability depends on phase coverage and the treatment of the long-period component.

\begin{figure}[t!]
\centering
\includegraphics[width=8.5cm]{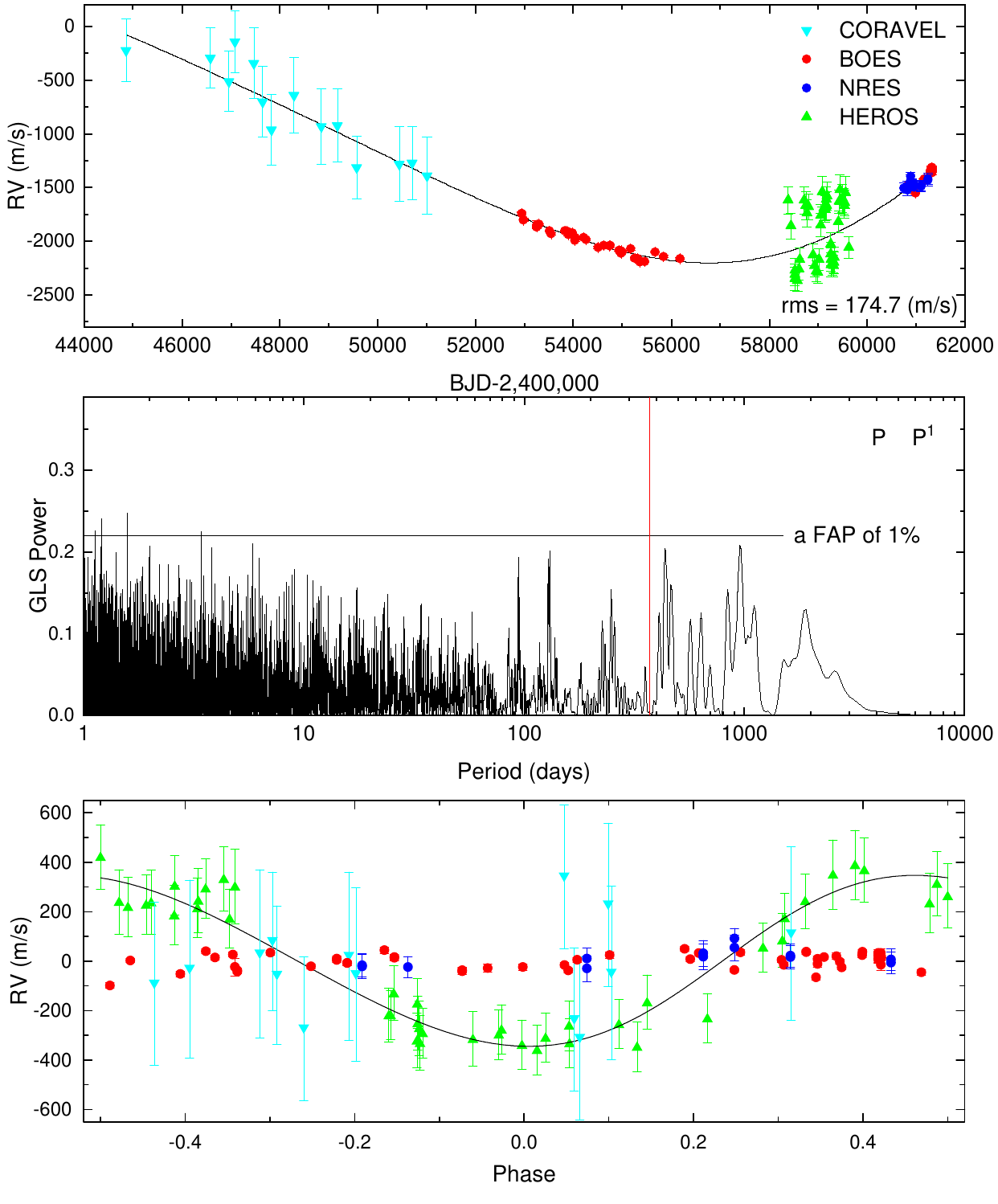}
\caption{Albireo Aa RVs over 1981--2026. Top: CORAVEL, BOES, NRES, and TIGRE/HEROS measurements with the fitted long-period model (solid curve; residual scatter $174.7~\mathrm{m\,s^{-1}}$). Middle: Residual GLS periodogram, with the reported 371-day period (vertical red line) and 1\% FAP threshold (horizontal line). No peak near 371~d exceeds this threshold. Bottom: Empirically detrended CORAVEL, BOES, and NRES RVs folded at $P=371.2$~d, compared with the HEROS data and reference model (solid curve) using its phase convention. The colors and symbols match those in the top panel. \label{f2}}
\end{figure}

\subsection{Period search for the combined RV data}
We analyzed 164 RV measurements spanning 1898--2026, combining our BOES and NRES observations with historical data.
The GLS periodogram shows a peak near $44\,495$~d ($121.82$~yr; Fig.~\ref{f4}), which we used to initialize the Keplerian fit. We fitted a single Keplerian model with independent dataset offsets and a linear trend, sampling the posterior using \texttt{Exo-Striker} \citep{2019ascl.soft06004T}. 
Table~\ref{tab4} lists the fitted RV offsets for the individual data sets. An absolute systemic velocity would require a common RV zero-point calibration.
The posterior estimates are $P=121.20^{+3.59}_{-3.44}$~yr, $K_{\rm Aa}=2.080^{+0.286}_{-0.279}~\mathrm{km\,s^{-1}}$, and $e=0.203^{+0.043}_{-0.042}$. The period and eccentricity are consistent with the joint RV--astrometric solution of \citet{2021MNRAS.502..328D}, whereas our median semi-amplitude is approximately 29\% smaller. The residual rms is $392.6~\mathrm{m\,s^{-1}}$, with larger residuals among the less precise historical measurements. No residual GLS peak exceeds the indicated 1\% FAP threshold, including near 371~d. For a fixed $M_{\rm Aa}=5.2\,M_\odot$, the binary mass function yields $M_{\rm Ac,min}=1.16^{+0.20}_{-0.19}\,M_\odot$ at $i=90^\circ$.
Adopting $i=156.15^\circ$ from \citet{2021MNRAS.502..328D} gives $M_{\rm Ac}=3.55^{+0.76}_{-0.67}\,M_\odot$ and a relative semimajor axis of approximately $50.5$~au. 
These conditional RV-based estimates exclude uncertainties in the adopted primary mass and inclination. If Ac is an unresolved subsystem, $M_{\rm Ac}$ represents its total mass. The orbital parameters and their comparison with the solution of \citet{2021MNRAS.502..328D} are provided in Appendix~\ref{app:orbital_parameters}.

To reassess the reported signal using relatively precise RV measurements, we analyzed the 1981--2026 subset, excluding the earlier Lick and LARC data. The long-period fit yields a residual rms of $174.7~\mathrm{m\,s^{-1}}$ (Fig.~\ref{f2}, upper panel), and the residual GLS periodogram  shows no peak near 371~days exceeding the indicated 1\% FAP threshold (middle panel). For a separate phase comparison at $P=371.2$~d, we simultaneously fitted offsets, empirical trends, and sinusoids with free amplitudes and phases to the CORAVEL, BOES, and NRES data, adopting linear trends for CORAVEL and NRES and a quadratic trend for BOES. Only the offsets and trends were subtracted, retaining the sinusoidal component. The resulting measurements were compared with the TIGRE/HEROS data and the reported model using its reconstructed phase convention (bottom panel). The reference curve is not a joint fit to these data. The BOES and NRES variations are substantially smaller than the reported HEROS semi-amplitude of $341\pm25~\mathrm{m\,s^{-1}}$ \citep{2022A&A...661A..49J}, whereas the larger CORAVEL uncertainties provide weaker constraints. This comparison supports a qualitative discrepancy with the reported amplitude, but its interpretation depends on the phase coverage, detrending, and accumulated ephemeris uncertainty. It therefore does not constitute a quantitative exclusion test.

   \begin{figure}
   \centering
   \includegraphics[width=8.5cm]{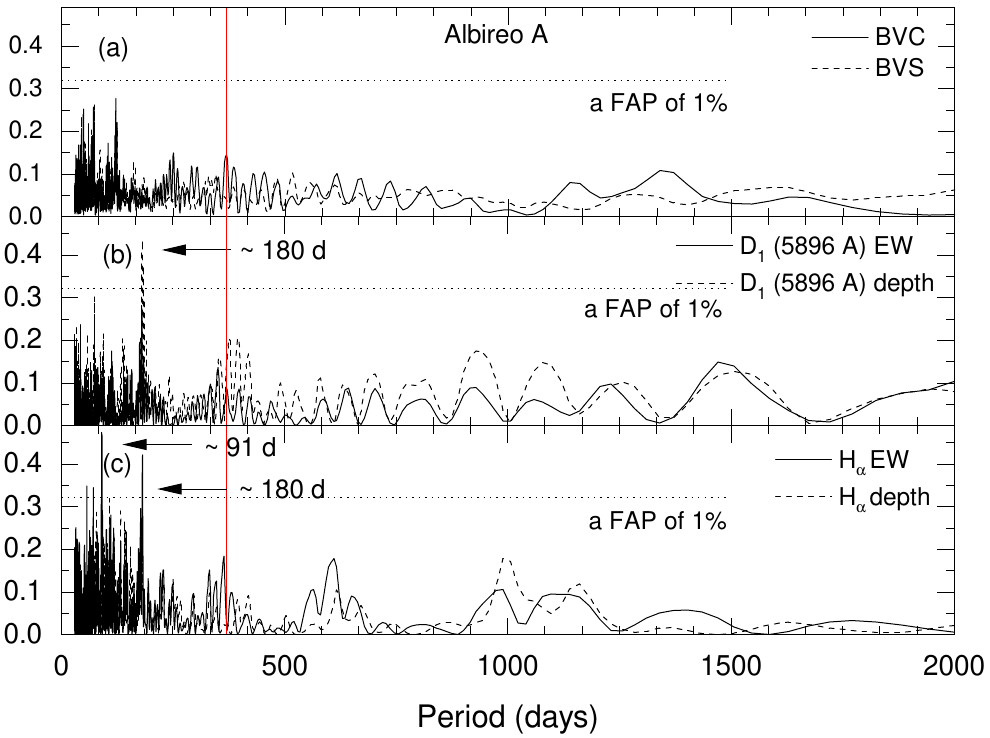}
      \caption{
GLS periodograms of spectroscopic activity diagnostics for Albireo~Aa. Panel (a): Mean GLS power for BVC (solid curve) and BVS (dashed curve) from three absorption lines near 6065, 6142, and 6162\,\AA. Panels (b) and (c): Periodograms of EW (solid curves) and line-depth (dashed curves) variations for Na\,I D$_1$ and H$\alpha$, respectively. The horizontal dotted lines indicate the adopted 1\% FAP thresholds and the vertical red line marks the reported 371-day RV period.
}
        \label{f3}
   \end{figure}
%

\section{Possible origins of the reported 371-day RV signal}

\citet{2022A&A...661A..49J} favor an orbital interpretation based on the signal's apparent phase stability and amplitude, the absence of a \textit{Hipparcos} photometric counterpart, and the short expected timescale of solar-like oscillations. However, the estimated rotational upper limit of approximately 618~days permits a 371-day rotation period, and other intrinsic variability remains possible. Motivated by the non-detection of the reported signal in our BOES/NRES RVs, we examined line bisectors, equivalent widths (EWs), and line depths for activity-related periodicities. These diagnostics probed variability during our observations but could not exclude stellar activity during the non-contemporaneous TIGRE/HEROS observations.

\subsection{Rotational modulation by surface inhomogeneities}

Surface inhomogeneities can distort spectral line profiles and produce rotationally modulated RV variations \citep{2001A&A...379..279Q}. We measured the bisector velocity span (BVS) and curvature (BVC) of three absorption lines near 6065, 6142, and 6162\,\AA. Figure~\ref{f3}(a) shows the mean GLS powers of the three lines for each diagnostic. Neither averaged periodogram shows a prominent common feature near 371~days.

\citet{2022A&A...661A..49J} find no corresponding periodicity in the \textit{Hipparcos} photometry. We analyzed SPOC PDCSAP light curves from five TESS sectors obtained between June 2021 and August 2024, spanning approximately 1142.5~d \citep{2015JATIS...1a4003R,2016SPIE.9913E..3EJ}. The dominant periodogram peaks range from 2.3 to 10.5~d and vary between sectors, with no persistent period established. The short sector durations, observational gaps, and photometric processing limit sensitivity to a 371-day variation. These light curves therefore provide no decisive test of the reported RV period or its physical origin.

\subsection{Chromospheric activity diagnostics}

We examined the EWs and line depths of Na\,I D$_1$ and H$\alpha$ for activity signatures near the reported 371-day RV period \citep{2007MNRAS.378.1007D,2007A&A...469..309C}. The EWs were measured within $\pm0.5$\,\AA\ and $\pm1.0$\,\AA\ of the respective line centers. Figure~\ref{f3}(b)--(c) shows their GLS periodograms. The Na\,I D$_1$ line depth exhibits a peak near 180~days above the indicated 1\% FAP threshold, while H$\alpha$ shows prominent peaks near 91 and 180~days. Neither diagnostic shows a peak above this threshold near 371~days. The shorter periods are close to one-quarter and one-half of a year, motivating checks for seasonal sampling, instrumental systematics, and telluric contamination before assigning a stellar origin. These measurements provide no significant activity counterpart at 371~days during our observations but do not exclude time-dependent intrinsic variability during the earlier TIGRE/HEROS observations.


\subsection{Long-period stellar variability}

Intrinsic variability in evolved giants can produce long-period RV signals that resemble orbital motion. For example, the approximately 702-day signal of $\gamma$~Draconis exhibited changes in amplitude and phase inconsistent with a simple, persistent Keplerian signal; oscillatory convective modes were proposed as a possible explanation \citep{2018AJ....155..120H}. The non-recovery of the 371-day signal in our independent BOES/NRES observations likewise questions its persistence, but does not establish a stellar origin or a common mechanism with $\gamma$~Draconis. Contemporaneous RV, photometric, and activity monitoring is needed to distinguish intrinsic variability from orbital motion and observational systematics.

\section{Discussion}
The independent BOES/NRES RVs do not recover a significant 371-day signal after subtraction of the long-period component. Their residual rms of $33.7~\mathrm{m\,s^{-1}}$ is substantially smaller than the reported semi-amplitude of $341\pm25~\mathrm{m\,s^{-1}}$ \citep{2022A&A...661A..49J}, challenging the persistence of the proposed Keplerian signal. The combined RV analysis includes the original HEROS observations and is therefore not an independent confirmation of this result. Quantitative exclusion requires joint modeling or injection--recovery tests accounting for the observing times, instrumental offsets, noise, and uncertainty in the long-period orbit.

Our spectroscopic diagnostics show no corresponding 371-day variation,
but their largely non-contemporaneous coverage limits our ability to
identify the origin of the earlier HEROS signal. The absence of activity
variations does not exclude an oscillatory origin, and intrinsic variability
with a changing amplitude or phase could reconcile the earlier detection
with our non-detection. The applicability of Rossby modes or oscillatory
convective modes requires further modeling. The reported period of
$371.2\pm5.6$~d is also close to one year, motivating renewed checks of
seasonal sampling, instrumental systematics, and the barycentric correction.
However, \citet{2022A&A...661A..49J} find no corresponding effects in
the spectral window, spectrograph temperatures, or RVs of approximately
50 other stars. Proximity to one year alone therefore does not establish
an observational origin; reanalysis of the original spectra and calibration
records is needed.

Our Aa--Ac orbital period and eccentricity are consistent with the joint RV--astrometric solution of \citet{2021MNRAS.502..328D}, whereas $K_{\rm Aa}=2.080^{+0.286}_{-0.279}~\mathrm{km\,s^{-1}}$ is approximately 29\% lower than their joint-fit semi-amplitude and consistent with their RV-only long-period estimate of $1.84^{+0.30}_{-0.23}~\mathrm{km\,s^{-1}}$. The analyses differ in their use of astrometric constraints and treatment of instrumental offsets. 
Given the limited phase coverage near the RV maximum and the larger uncertainties of the historical measurements, the fitted dataset offsets may covary with \(K_{\rm Aa}\). This covariance could partly account for the difference from the joint RV–astrometric solution of Drimmel et al. (2021).
The low-mass estimate for Aa and speculation about a black hole companion to Aa discussed by \citet{2018A&A...620L...2B} were conditional on 214- and 69-yr orbital solutions, respectively, and are distinct from the subsequent hypothesis of additional mass associated with Ac. Solving the full binary mass function at a fixed $M_{\rm Aa}=5.2\,M_\odot$ and $i=156.15^\circ$ yields $M_{\rm Ac}=3.55^{+0.76}_{-0.67}\,M_\odot$, corresponding to $q\simeq0.68$. This central value is closer to the visible component's evolutionary mass estimate of $2.7\,M_\odot$ than the published dynamical estimate of $5.23\,M_\odot$. The reduction in the inferred mass excess depends on the adopted assumptions and does not resolve the discrepancy with the astrometrically constrained mass ratio $q=1.25^{+0.19}_{-0.17}$. Furthermore, the two mass estimates have overlapping uncertainty intervals and rely on different primary-mass constraints, while our quoted uncertainties exclude those in $M_{\rm Aa}$ and $i$. A joint RV--astrometric reanalysis incorporating the new observations is therefore required to assess whether additional unseen mass associated with Ac is needed.

\begin{acknowledgements}
BCL and YHC acknowledge partial support by the KASI (Korea Astronomy and Space Science Institute) grant 2026-1-904-01.
MGP was supported by the Basic Science Research Program through the NRF funded by the Ministry of Education (RS-2019-NR045193, RS-2018-NR031074) and KASI under the R\&D program supervised by the Ministry of Science, ICT and Future Planning.
SHG acknowledges support by the National Natural Science Foundation of China (NSFC) (grants Nos. 10373023, 10773027 and U1531121), support by the Yunnan Fundamental Research Project (grant No. 202305AS350009), and the science research grant from the China Manned Space Project.
BL acknowledges support by the NRF grant funded by MSIT (Grant No. RS-2022-NR072247).
GV and GG were supported by the Russian Science Foundation (RSF), project no. 25-1200003. 
\end{acknowledgements}

%

\onecolumn
\begin{appendix}


\counterwithin{table}{section}

\section{RV measurements}
\label{app:rv}

Tables~\ref{tab1} and~\ref{tab2} list the BOES and NRES measurements, respectively, with observation times, RVs, and formal uncertainties. The BOES velocities are relative measurements; the NRES site is identified for each observation.

\FloatBarrier

\begin{table}[!htbp]
\centering
\caption{Relative BOES RV measurements of Albireo A from November 2003 to October 2026}
\label{tab1}
\footnotesize
\begin{tabular}{ccccccccc}
\hline
\hline
BJD & RV & $\pm \sigma$ &
BJD & RV & $\pm \sigma$ &
BJD & RV & $\pm \sigma$ \\
$-$2,400,000 & {m\,s$^{-1}$} & {m\,s$^{-1}$} &
$-$2,400,000 & {m\,s$^{-1}$} & {m\,s$^{-1}$} &
$-$2,400,000 & {m\,s$^{-1}$} & {m\,s$^{-1}$} \\
\hline
52948.966813   &   256.4  &   12.1  &   54037.975006  &     32.3   &    10.2  &   60822.211885   &   495.0   &     9.2  \\ 
52948.970829   &   253.4  &   11.5  &   54210.319348  &     30.5   &    12.0  &   60836.088953   &   518.3   &    12.1  \\ 
52977.928675   &   192.3  &   12.1  &   54262.287601  &     11.4   &     9.9  &   60993.917437   &   443.6   &    12.0  \\ 
52977.933061   &   196.6  &   12.2  &   54506.394852  &    -62.4   &    10.2  &   61155.210972   &   565.2   &    15.5  \\ 
53252.060681   &   147.9  &   36.0  &   54617.230791  &    -44.4   &     8.7  &   61170.211580   &   574.5   &    12.6  \\ 
53253.113495   &   128.8  &    8.9  &   54736.008122  &    -48.4   &    10.0  &   61296.045268   &   628.2   &    12.1  \\ 
53253.117673   &   133.4  &   10.2  &   54752.033371  &    -42.3   &    10.3  &   61296.045268   &   648.9   &    13.2  \\ 
53300.007052   &   153.6  &   10.1  &   54931.297535  &    -88.0   &     8.8  &   61304.087560   &   662.2   &    12.6  \\ 
53300.019042   &   153.3  &   10.4  &   54970.272646  &    -94.9   &     8.8  &   61321.960115   &   654.7   &    13.2  \\ 
53511.135073   &    91.9  &    8.9  &   54971.250480  &   -115.4   &     8.8  &   61321.960115   &   659.0   &    14.2  \\ 
53545.163733   &    65.6  &   11.0  &   54995.166156  &   -104.5   &     9.7  &   61321.960115   &   676.9   &    12.4  \\ 
53821.312893   &    91.6  &    9.1  &   55171.901428  &    -74.1   &    13.1  &   61321.960115   &   671.7   &    16.4  \\ 
53867.218291   &    87.3  &    8.6  &   55250.392640  &   -162.7   &    10.1  &   61321.960115   &   681.6   &    13.2  \\ 
53867.224056   &    89.1  &    9.1  &   55321.328844  &   -166.2   &     8.6  &   61323.043727   &   665.7   &    11.7  \\ 
53891.207195   &    84.6  &    8.6  &   55356.189659  &   -198.6   &     9.4  &   61323.043727   &   669.4   &    12.4  \\ 
53899.274938   &    59.1  &   10.2  &   55455.986565  &   -191.9   &    10.6  &   61323.043727   &   660.3   &    11.3  \\ 
53982.064609   &    71.5  &   10.9  &   55671.288943  &   -103.0   &     9.2  &   61323.043727   &   681.9   &    16.1  \\ 
54026.966630   &     3.0  &   10.1  &   55841.985248  &   -145.7   &     9.1  &   61323.085391   &   633.9   &    21.3  \\ 
54037.953063   &    26.8  &   10.5  &   56177.024476  &   -167.4   &     9.0  &                  &           &          \\ 

\hline
\end{tabular}
\end{table}

\FloatBarrier
\begin{table}[!htbp]
\centering
\caption{RV measurements for Albireo from
March 2025 to July 2026 using NRES.}
\label{tab2}
\footnotesize
\begin{tabular}{lccc}
\hline
\hline
BJD & RV & $\pm \sigma$ & Site \\
$-$2,400,000 & {m\,s$^{-1}$} & {m\,s$^{-1}$} & \\
\hline
60749.97120	& -24381   & 43	&	 McDonald  \\ 
60826.35450	& -24363	&  43	&  Wise      \\ 
60826.35913	& -24403 	&  52	&  Wise      \\ 
60889.35209	& -24312   &	52	&	 Wise      \\ 
60889.35772	& -24275	&  41	&  Wise      \\ 
60913.26622	& -24342	&  48	&  Wise      \\ 
60913.27084	& -24348 	&  48	&  Wise      \\ 
60956.19550	& -24353 	&  44	&  Wise      \\ 
60956.20012	& -24366	&  45	&  Wise      \\ 
61101.59647	& -24361	&  47	&  Wise      \\ 
61101.60110	& -24366 	&  49	&  Wise      \\ 
61247.24643	& -24297	&  52	&  Wise      \\ 
61247.25105	& -24311	&  52	&  Wise      \\ 

\hline
\end{tabular}
\end{table}

\FloatBarrier
\section{Stellar parameters used for comparison\label{sec:star}}
For Aa, \citet{2022A&A...661A..49J} obtained $T_{\rm eff}=4358\pm10$~K, $\log g=1.68\pm0.03$, $[\mathrm{M/H}]=-0.08\pm0.01$, and $v\sin i_\star=4.45\pm0.20~\mathrm{km\,s^{-1}}$. For an adopted mass of $5.2\,M_\odot$, these imply $R_\star\simeq55\,R_\odot$ and $P_{\rm rot}/\sin i_\star\simeq618$~d, providing a conditional upper limit on the rotation period. We fix $M_{\rm Aa}=5.2\,M_\odot$ for the RV-based mass calculation and use the evolutionary value $2.7\pm0.1\,M_\odot$ for the visible component of Ac only as a comparison \citep{2021MNRAS.502..328D}. It is not the mass adopted in our dynamical inference. An unresolved Ac subsystem would contribute its total mass to the binary mass function.

\section{Combined RV data and period analysis}
Figure C.1 shows the combined RV measurements, long-period model, residuals, and GLS periodograms. It provides context for the long-period solution; the independent test of the proposed 371-day signal rests on the BOES/NRES observations.

\setcounter{figure}{0}
\renewcommand{\thefigure}{C.\arabic{figure}}

\begin{figure}[!htbp]
\centering
\includegraphics[width=8.5cm]{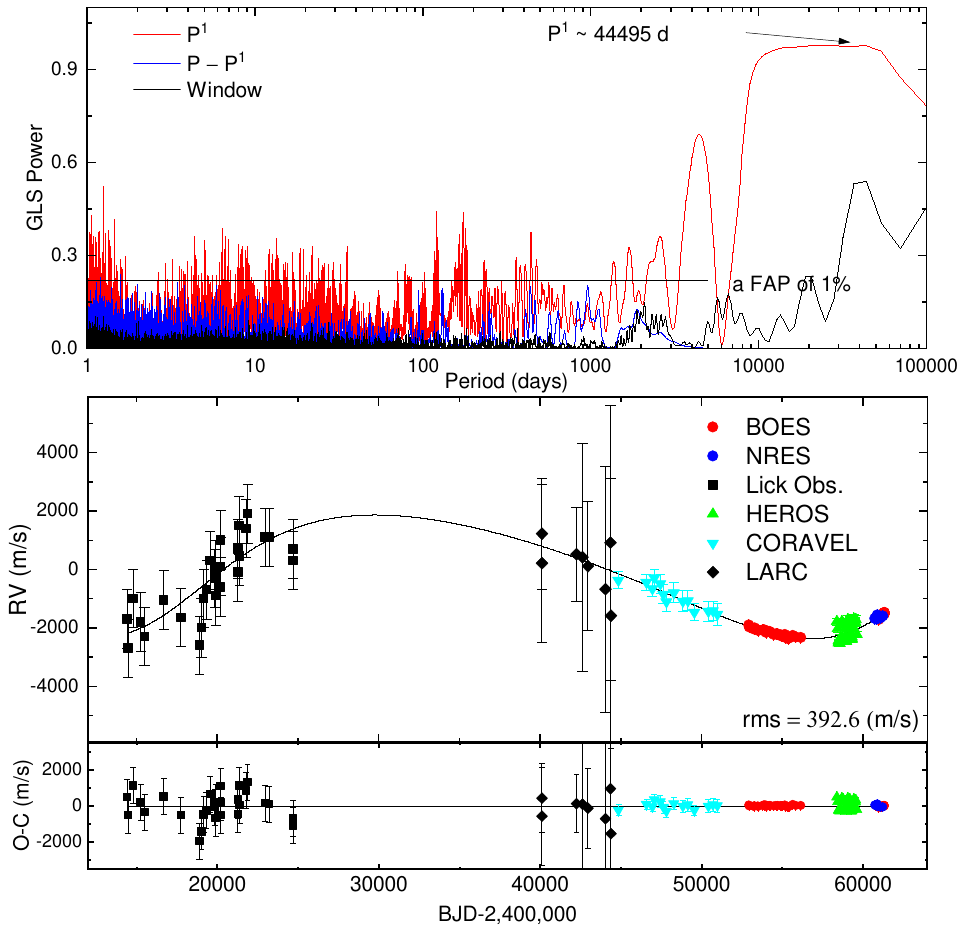}
\caption{
GLS periodograms and combined RV measurements of Albireo~Aa spanning 1898--2026.
The upper panel shows the GLS periodograms before (red) and after (blue) subtraction of the long-period model; the peak near $44\,495$~d ($\approx122$~yr) is removed, and no residual peak near 371~d exceeds the 1\% FAP threshold.
The black curve denotes the spectral window.
The middle panel shows the BOES, NRES, Lick, TIGRE/HEROS, CORAVEL, and LARC measurements after removal of the fitted velocity offsets, together with the best-fitting long-period model ($P\approx121$~yr).
The bottom panel shows the post-fit residuals, with an rms scatter of $392.6~\mathrm{m\,s^{-1}}$.}
 \label{f4}
\end{figure}

\FloatBarrier
\section{Orbital and physical parameters for Albireo Aa--Ac}
\label{app:orbital_parameters}

\begin{table}[!htbp]
\centering
\caption{Orbital and physical parameters for Albireo Aa--Ac.}
\label{tab4}
\footnotesize
\setlength{\tabcolsep}{6pt}

\begin{tabular}{lccc}
\hline\hline
Parameter & Unit & \citet{2021MNRAS.502..328D}
& Current RV analysis \\
\hline
Orbital period, $P$
& d & $44433^{+1220}_{-1059}$ & $44268.50^{+1311.19}_{-1257.99}$ \\
& yr & $121.65^{+3.34}_{-2.90}$ & $121.20^{+3.59}_{-3.44}$ \\

RV semi-amplitude, $K_{\rm Aa}$
& $\mathrm{km\,s^{-1}}$
& $2.91^{+0.09}_{-0.12}$ & $2.080^{+0.286}_{-0.279}$ \\

Eccentricity, $e$
& --- & $0.20^{+0.01}_{-0.02}$ & $0.203^{+0.043}_{-0.042}$ \\

Linear RV trend
& $\mathrm{m\,s^{-1}\,d^{-1}}$
& --- & $-0.00077 \pm 0.09059$ \\

Periastron epoch, $T_{\rm peri}$
& JD & --- & $2372555.49$ \\

Argument of periastron, $\omega_{\rm Aa}$
& deg & $234.72^{+1.88}_{-2.24}$\textsuperscript{a}
& $233.25^{+10.66}_{-11.15}$ \\

Mean anomaly, $M_0$
& deg & --- & $340.47^{+11.43}_{-13.54}$ \\

Mean longitude, $\lambda$
& deg & --- & $212.28^{+11.03}_{-10.98}$ \\

Ascending-node longitude, $\Omega$
& deg & $84.43^{+5.27}_{-4.50}$ & --- \\

Inclination, $i$
& deg & $156.15^{+2.90}_{-2.63}$ & $156.15$ (adopted) \\
\hline

Primary mass, $M_{\rm Aa}$
& $M_\odot$ & $4.21^{+2.87}_{-1.57}$ & $5.2$ (adopted) \\

Evolutionary mass of Aa
& $M_\odot$ & $5.2 \pm 0.1$ & --- \\

Evolutionary mass of visible Ac
& $M_\odot$ & $2.7 \pm 0.1$ & --- \\

Relative semimajor axis ($i=90^\circ$)
& au & --- & $45.36^{+1.24}_{-1.14}$ \\

Relative semimajor axis (adopted $i$)
& au & $\sim51.7$ & $\simeq50.5$ \\

Minimum companion mass, $M_{\rm Ac,min}$
& $M_\odot$ & $\simeq1.52$\textsuperscript{b}
& $1.16^{+0.20}_{-0.19}$ \\

Companion mass, $M_{\rm Ac}$
& $M_\odot$ & $5.23^{+3.08}_{-1.69}$
& $3.55^{+0.76}_{-0.67}$ \\
\hline

BOES RV offset  & $\mathrm{m\,s^{-1}}$ & --- & $2120 \pm 260$ \\
NRES RV offset  & $\mathrm{m\,s^{-1}}$ & --- & $-22750 \pm 260$ \\
Lick obs. RV offset  & $\mathrm{m\,s^{-1}}$ & --- & $-23440^{+440}_{-460}$ \\
HEROS RV offset  & $\mathrm{m\,s^{-1}}$ & --- & $-23040 \pm 260$ \\
CORAVEL RV offset  & $\mathrm{m\,s^{-1}}$ & --- & $-23230^{+210}_{-200}$ \\
LARC RV offset  & $\mathrm{m\,s^{-1}}$ & --- & $-23700 \pm 1100$ \\
\hline

$N_{\rm obs}$ & --- & --- & $164$ \\
Post-fit rms & $\mathrm{m\,s^{-1}}$ & --- & $392.6$ \\
\hline
\end{tabular}

\par\medskip
\begin{minipage}{0.95\linewidth}
\footnotesize
\textit{Notes.} The mass estimates are conditional on the adopted
$M_{\rm Aa}$ and $i$. For an unresolved Ac subsystem, $M_{\rm Ac}$
denotes its total mass. RV offsets are posterior medians with
68.3\% equal-tailed credible intervals.
\textsuperscript{a} Shifted by $180^\circ$ to refer to Aa's orbit.
\textsuperscript{b} Calculated from the published central $P$, $K$, and
$e$, with $M_{\rm Aa}=4.21\,M_\odot$ and $i=90^\circ$.
\end{minipage}
\end{table}

\end{appendix}
\end{document}